\pdfoutput=1
\documentclass[11pt,a4paper]{article}

\usepackage[utf8]{inputenc}
\usepackage[margin=1in]{geometry}
\usepackage{amsmath,amssymb,amsthm}
\usepackage{graphicx}
\usepackage{booktabs}
\usepackage{siunitx}
\usepackage{caption}
\usepackage{natbib}
\usepackage{microtype}
\usepackage{xcolor}
\usepackage{hyperref}
\usepackage{doi}
\usepackage{url}
\usepackage{authblk}

\hypersetup{
    colorlinks=true,
    linkcolor={blue!60!black},
    citecolor={blue!60!black},
    urlcolor={blue!60!black}
}

\newcommand{\ece}{\mathrm{ECE}}
\newcommand{\bss}{\mathrm{BSS}}
\newcommand{\brier}{\mathrm{BS}}
\newcommand{\Th}[1]{T\!-\!#1}
\newcommand{\pp}{\,\text{pp}}

\title{\textbf{How Efficient Are Prediction Markets?\\[0.3em]
\large Evidence from 766 Million Polymarket Trades}}

\author[1]{Stylianos Kampakis\thanks{Corresponding author: \texttt{stelios@thetesseractacademy.com}}}
\author[2]{Jiaqi Sun}
\author[2]{Nikan Firoozye}

\affil[1]{\small Tesseract Academy (\url{https://tesseract.academy}), London, UK}
\affil[2]{\small Department of Computer Science, University College London, London, UK}

\date{\today}

\begin{document}

\maketitle

\begin{abstract}
Prediction-market prices are widely interpreted as implied probabilities of real-world events. However, venue-wide statistical accuracy neither implies that prices are informationally unbeatable nor that observed mispricings constitute tradable alpha. This paper presents an empirical investigation of market efficiency on Polymarket from 2022 to 2026, evaluating a frozen universe of \num{491202} standard, cleanly resolved markets constructed from \num{766412707} on-chain trades and \num{1233} historical order-book series. We establish a three-tier hierarchy of efficiency claims: \emph{calibration}, \emph{incremental prediction}, and \emph{tradable execution}. 

We report four principal findings. First, while aggregate prices demonstrate substantial forecasting skill (Brier Skill Score between 0.54 and 0.73), calibration errors are heavily concentrated in thin contracts: at seven days before close, Expected Calibration Error ($\ece$) in the lowest-volume quartile is triple that of the highest ($>3\pp$ vs.\ $<1\pp$), with \SI{86}{\percent} of this gap surviving quote-freshness controls. Second, the apparent improvement in calibration near close is an artifact of administrative countdown clocks; re-anchoring to outcome-independent information clocks shows flat or reversing calibration profiles. Third, a prominent count-weighted reverse favourite--longshot bias ($-12.3\pp$ gap in $[0.90, 0.95]$ favourites) completely reverses under volume weighting ($+6.3\pp$), revealing that the anomaly is located in economically negligible markets (median sports favourite volume: \$37). Fourth, a leakage-safe gradient-boosting model fails to outperform raw market prices out-of-sample (AUC \num{0.9554} vs.\ \num{0.9563}), and candidate order-book taker strategies yield negative returns ($-14\%$ to $-53\%$) after fees and half-spreads, while passive maker profitability collapses above a \$15 capital cap. We conclude that Polymarket is highly efficient where capital is committed, while apparent statistical anomalies reside precisely where credible execution is impossible.
\\[0.8em]
\\[0.3em]
\end{abstract}

\section{Introduction}
\label{sec:intro}

Prediction markets allow market participants to trade state-contingent claims that pay a fixed cash flow if a specified real-world event occurs and zero otherwise. Under risk neutrality and standard frictionless market conditions, the equilibrium price $p \in [0,1]$ of a binary contract can be directly interpreted as the market's consensus probability of the event \citep{wolfers2004,manski2006}. Because each contract has an unambiguous, observable terminal outcome $y \in \{0,1\}$, prediction markets provide an ideal empirical laboratory to test the informational efficiency of financial markets \citep{fama1970}.

Historically, empirical studies focused on election markets such as the Iowa Electronic Markets, concluding that prediction markets generally outperform polls and expert consensus \citep{berg2008}. Over the 2022--2026 period, however, the landscape of information aggregation shifted dramatically with the emergence of decentralized, order-book-based prediction venues. Polymarket, built on the Polygon blockchain, expanded from roughly 27 active markets per day in 2020 to over 41,000 in 2026, capturing billions of dollars in volume across politics, macroeconomics, geopolitics, sports, and science.

Despite this explosive growth, evaluating whether modern prediction markets are ``efficient'' presents profound econometric and microstructure challenges. First, aggregate catalogue growth heavily inflates the listing count with thinly traded contracts: approximately \SI{96}{\percent} of all markets in our four-year sample were created in 2025--2026, creating a heavy long tail of illiquid listings. Second, standard accuracy metrics (such as the Brier score) computed across an entire venue can easily conflate informative, deep markets with stale, uninformative ones. Third, statistical miscalibration does not automatically translate into tradable excess returns: bid--ask spreads, exchange fees, adverse selection, and finite order-book depth can rapidly consume apparent statistical anomalies.

\begin{figure}[t]
\centering
\includegraphics[width=0.90\textwidth]{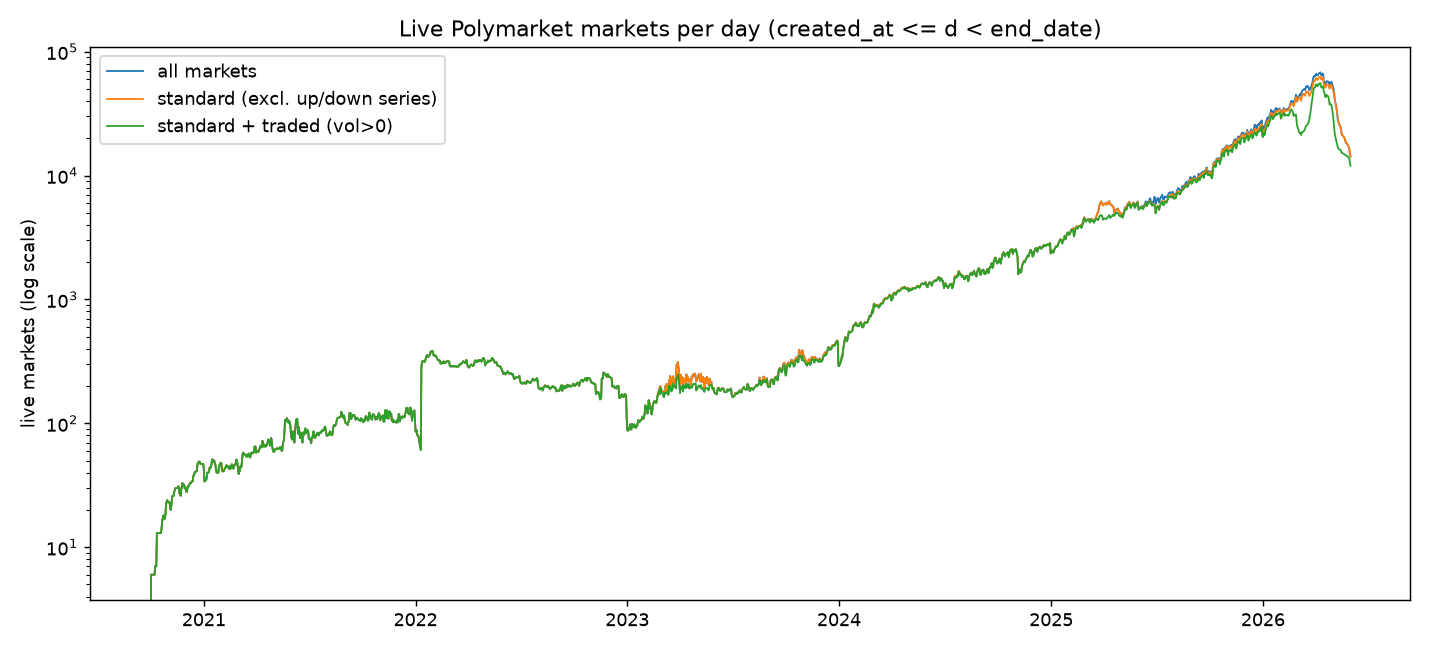}
\caption{Daily live-market counts on Polymarket from metadata records (logarithmic scale). Thesis tests commence with the continuous trade tape on 21 November 2022.}
\label{fig:live-markets}
\end{figure}

To address these challenges, this paper proposes a strict, layered hierarchy of efficiency claims:
\begin{enumerate}
    \item \textbf{Calibration Efficiency:} Do quoted market prices match empirical outcome frequencies across the cross-section and across time horizons?
    \item \textbf{Predictive Efficiency:} Can an econometric or machine-learning model, restricted strictly to information available at the snapshot time, improve upon the market-implied probability out of sample?
    \item \textbf{Execution Efficiency:} Do candidate trading signals generated by statistical anomalies survive economic volume weighting, exchange fees, bid--ask spreads, slippage, and observable order-book capacity?
\end{enumerate}

Using a comprehensive dataset comprising \num{766412707} on-chain trade records and a frozen universe of \num{491202} standard, cleanly resolved markets, alongside \num{1233} historical order-book series, we conduct a systematic evaluation across this three-tier framework.

Our core finding is conditional: \emph{Polymarket is remarkably informationally efficient in liquid, economically active markets, while its most prominent statistical biases reside in thin, stale contracts where execution is impossible.} Specifically:
\begin{itemize}
    \item \textbf{Aggregate Skill and the Liquidity Gradient:} Market prices exhibit substantial forecasting power over base-rate benchmarks across all horizons ($\bss \in [0.54, 0.73]$). However, calibration error is three times larger in the lowest-volume quartile than in the highest quartile. Over \SI{86}{\percent} of this gap persists after enforcing a 48-hour trade-freshness filter, showing that low liquidity reflects structural informational frictions rather than simple timestamp staleness.
    \item \textbf{The Administrative Clock Illusion:} Price discovery appears to accelerate near the official closing time under an administrative countdown clock ($T - \text{close}$). However, when re-anchored to outcome-independent information clocks (such as the moment quotes exit a neutral band or make their final material move), calibration is flat or deteriorating. Apparent near-close learning is largely a measurement artifact caused by administrative close times lagging the actual arrival of event information.
    \item \textbf{The Reverse Favourite--Longshot Illusion:} In unweighted listings, Polymarket displays a pronounced reverse favourite--longshot bias: longshots ($p \in [0.05, 0.10]$) are underpriced ($+3.4\pp$) and favourites ($p \in [0.90, 0.95]$) are severely overpriced ($-12.3\pp$). However, weighting by pre-cutoff committed volume completely reverses the sign of the favourite gap (to $+6.3\pp$). In sports, where the count-weighted gap is largest ($-6.9\pp$), the median market had traded only \$37 prior to the snapshot.
    \item \textbf{Failure of Alpha under Predictive and Execution Gates:} A leakage-safe gradient-boosting model trained on pre-2026 data fails to outperform the contemporaneous market price on a 228,809-observation temporal holdout (AUC \num{0.9554} vs.\ \num{0.9563}). In order-book execution backtests, all candidate taker strategies yield negative returns ($-14\%$ to $-53\%$) after fees and spreads. Passive market making yields positive returns only under micro-scale assumptions ($\le \$15$/market) and plunges into deep losses at scale.
\end{itemize}

\section{Data and Empirical Methodology}
\label{sec:methodology}

\subsection{Data Lineage and Frozen Market Universe}

The empirical analysis draws on two primary data sources:
\begin{enumerate}
    \item \textbf{Broad Trade Tape \& Metadata:} The Hugging Face SII Polymarket dataset, containing \num{766412707} reconstructed on-chain \texttt{OrderFilled} transactions and \num{1019069} market metadata records spanning 21 November 2022 to 4 May 2026.
    \item \textbf{Historical Order-Book Archive:} The Telonex microstructure export (26 June 2026), containing \num{1233} markets with full Level-2/Level-3 quotes, book snapshots, and trade records.
\end{enumerate}

To prevent look-ahead bias and data snooping, we freeze the primary research universe prior to testing. A market enters the universe if it: (i) is a standard event market (excluding mechanical, short-horizon automated ``Up/Down'' series); (ii) resolves cleanly with a final terminal price $\ge 0.95$ for one outcome; (iii) contains positive traded volume; (iv) possesses internally consistent timestamps; and (v) was created between 21 November 2022 and 30 April 2026. This yields a clean universe of $N = \num{491202}$ markets.

\subsection{Known-at-Time Snapshots and Freshness}

For each market $m$ with administrative close $t_{c,m}$, we construct fixed-horizon snapshots at seven target rungs $h \in \{\Th{30d}, \Th{14d}, \Th{7d}, \Th{72h}, \Th{24h}, \Th{6h}, \Th{1h}\}$. The snapshot price $p_{m,h}$ is defined as the price of the final trade executed at or before $t_{m,h} = t_{c,m} - h$:
\begin{equation}
p_{m,h} = \text{price of last trade with timestamp } \tau \le t_{m,h}.
\end{equation}
This backward-join construction strictly prevents future trade leakage. We define the trade age (staleness) as $s_{m,h} = t_{m,h} - \tau^\star_{m,h}$. A snapshot is classified as \emph{fresh} if $s_{m,h} \le 48\text{ hours}$. Cumulative pre-cutoff volume $V_{m,h}$ is aggregated strictly over $\tau \le t_{m,h}$. The resulting efficiency atlas comprises \num{1401619} market--horizon observations.

\subsection{Calibration Metrics and Scoring Rules}

Let $p_m \in [0,1]$ be the quoted price and $y_m \in \{0,1\}$ be the binary outcome. For $B$ discrete price bins with $n_b$ markets per bin, Expected Calibration Error ($\ece$) is defined as:
\begin{equation}
\ece = \sum_{b=1}^B \frac{n_b}{N} \left| \bar{y}_b - \bar{p}_b \right|.
\end{equation}
We report signed calibration gaps $\Delta_b = \bar{y}_b - \bar{p}_b$, where $\Delta < 0$ denotes overpricing and $\Delta > 0$ denotes underpricing.

Overall probabilistic accuracy is measured via the Brier Score ($\brier$) and decomposed into reliability, resolution, and uncertainty components \citep{murphy1973}:
\begin{equation}
\brier = \frac{1}{N}\sum_{m=1}^N (p_m - y_m)^2 = \underbrace{\frac{1}{N}\sum_{b=1}^B n_b (\bar{p}_b - \bar{y}_b)^2}_{\text{Reliability (Calibration Loss)}} - \underbrace{\frac{1}{N}\sum_{b=1}^B n_b (\bar{y}_b - \bar{y})^2}_{\text{Resolution (Discrimination)}} + \underbrace{\bar{y}(1-\bar{y})}_{\text{Uncertainty}}.
\end{equation}
The Brier Skill Score relative to an unconditional marginal base rate $\bar{y}$ is:
\begin{equation}
\bss = 1 - \frac{\brier}{\brier_{\text{base}}}.
\end{equation}

\subsection{Information Clocks vs.\ Administrative Clocks}

To test whether price discovery reflects true learning or an administrative countdown artifact, we evaluate calibration along four distinct clocks:
\begin{enumerate}
    \item \textbf{Administrative Clock:} Time elapsed prior to official listed market close $t_{c,m}$.
    \item \textbf{Winner-Crossing Clock:} Time relative to the first point when the eventual winning outcome crosses $p \ge 0.80$.
    \item \textbf{Band-Exit Clock (Outcome-Independent):} Time relative to when the market price first permanently exits the neutral uncertainty band $[0.30, 0.70]$.
    \item \textbf{Last-Material-Move Clock (Outcome-Independent):} Time relative to the final absolute price move exceeding $15\pp$.
\end{enumerate}
We compare core $\ece$ (excluding mechanically settled bins $p \ge 0.95$) across a fixed sub-universe of markets observed at all horizons.

\section{Empirical Results}
\label{sec:results}

\subsection{Aggregate Forecast Quality and the Liquidity Gradient}

Polymarket prices exhibit substantial aggregate predictive power. Table~\ref{tab:bss} reports the Brier Skill Score at the $\Th{24h}$ horizon across market duration buckets. The skill score is uniformly positive, rising from \num{0.28} for ultra-short markets ($\le 2$ days) to \num{0.91} for long-lived markets ($>30$ days).

\begin{table}[htbp]
\centering
\small
\caption{Brier Skill Score at $\Th{24h}$ by market duration. Positive values denote improvement over an unconditional base-rate forecast.}
\label{tab:bss}
\begin{tabular}{l c c}
\toprule
\textbf{Market Duration} & \textbf{Market Count ($N$)} & \textbf{Brier Skill Score ($\bss$)} \\
\midrule
$\le 2$ days & \num{129582} & 0.28 \\
$2$--$7$ days & \num{142819} & 0.50 \\
$7$--$30$ days & \num{110424} & 0.69 \\
$>30$ days & \num{46359} & 0.91 \\
\bottomrule
\end{tabular}
\end{table}

\begin{figure}[htbp]
\centering
\includegraphics[width=0.88\textwidth]{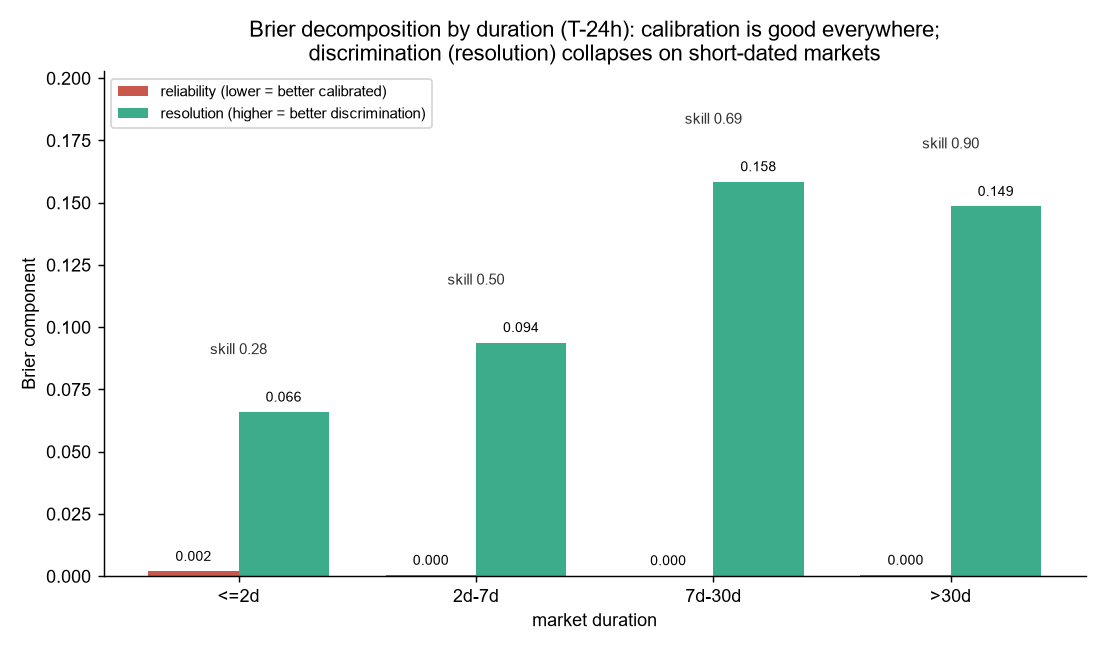}
\caption{Brier score decomposition into reliability (calibration loss) and resolution components at $\Th{24h}$, grouped by market duration.}
\label{fig:brier-decomposition}
\end{figure}

The Brier decomposition (Figure~\ref{fig:brier-decomposition}) confirms that the aggregate reliability component is near zero across all duration cohorts. Forecast variance is almost entirely driven by resolution---the market's ability to separate winners from losers---rather than systemic over- or under-confidence.

\begin{figure}[htbp]
\centering
\includegraphics[width=0.86\textwidth]{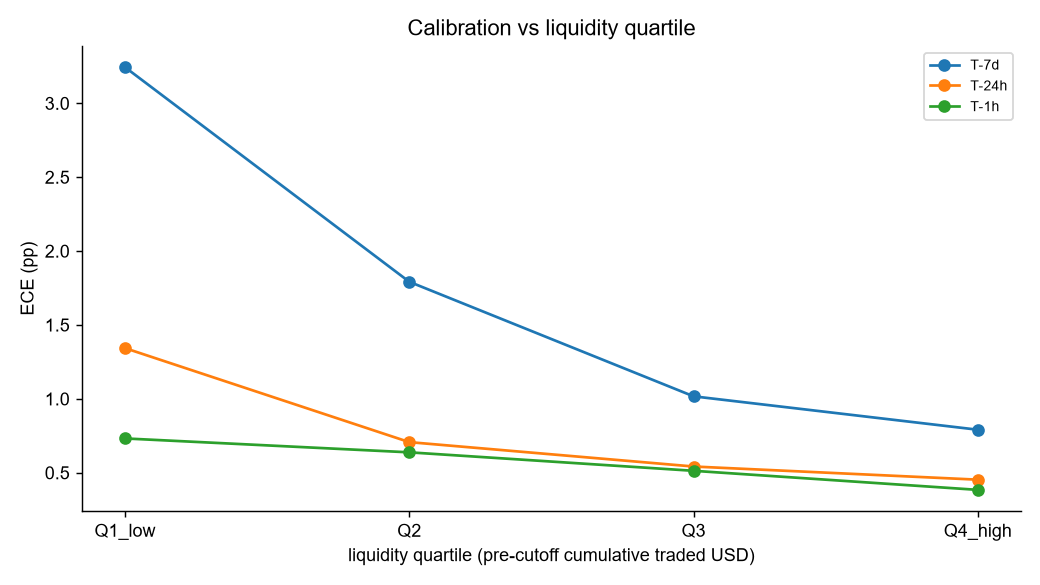}
\caption{Expected Calibration Error by pre-cutoff volume quartile across observation horizons.}
\label{fig:liquidity-calibration}
\end{figure}

However, aggregate accuracy conceals a severe liquidity gradient. Figure~\ref{fig:liquidity-calibration} displays $\ece$ stratified by known-at-time pre-cutoff volume quartiles across horizons. At $\Th{7d}$, the least liquid quartile suffers an $\ece$ of over $3.0\pp$, whereas the most liquid quartile achieves an $\ece$ below $1.0\pp$. Restricting the sample to fresh trades ($s_{m,h} \le 48\text{h}$) reduces the thin-minus-thick gap only slightly, from $2.33\pp$ to $2.01\pp$; thus, \SI{86}{\percent} of the miscalibration in thin markets reflects genuine market thinness rather than stale prices.

\subsection{Price Discovery and Measurement Clocks}

\begin{figure}[htbp]
\centering
\includegraphics[width=0.88\textwidth]{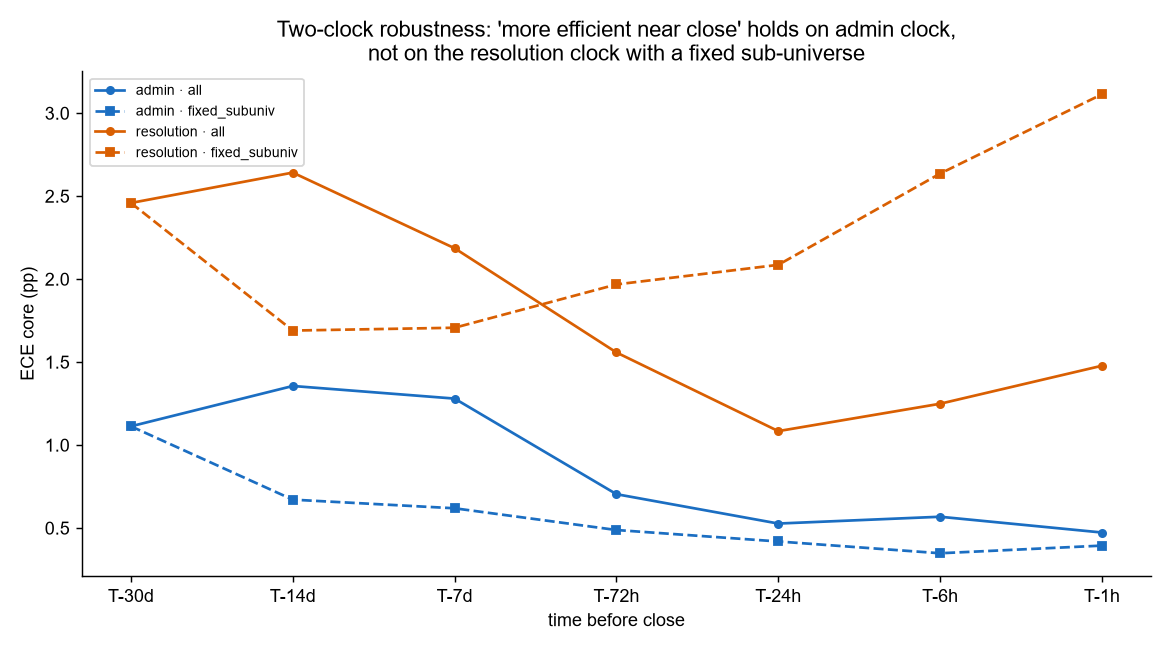}
\caption{Core $\ece$ under administrative vs.\ winner-crossing clocks for changing vs.\ fixed market universes.}
\label{fig:two-clock}
\end{figure}

Under the conventional administrative clock, market calibration appears to improve monotonically as close approaches (Table~\ref{tab:clocks}, Figure~\ref{fig:two-clock}), with core $\ece$ dropping from $1.11\pp$ at $\Th{30d}$ to $0.39\pp$ at $\Th{1h}$ on a fixed sub-universe of \num{20725} markets.

\begin{table}[htbp]
\centering
\small
\caption{Core $\ece$ ($\pp$) on a fixed sub-universe under alternative measurement clocks.}
\label{tab:clocks}
\begin{tabular}{l c c c l}
\toprule
\textbf{Measurement Clock} & $\mathbf{\Th{30d}}$ & $\mathbf{\Th{7d}}$ & $\mathbf{\Th{1h}}$ & \textbf{Observed Trajectory} \\
\midrule
Administrative End Date & 1.11 & 0.88 & 0.39 & Monotonic improvement \\
Winner-Crossing Clock & 2.40 & 2.55 & 2.87 & Flat / slight reversal \\
Band-Exit Clock & 2.45 & 2.51 & 2.82 & Flat / slight reversal \\
Last-Material-Move Clock & 3.02 & 3.84 & 5.20 & Substantial reversal \\
\bottomrule
\end{tabular}
\end{table}

However, when time is measured relative to information arrival proxies, this learning curve vanishes. Under the outcome-independent Band-Exit clock, $\ece$ is $2.45\pp$ at $\Th{30d}$ and $2.82\pp$ at $\Th{1h}$. Under the Last-Material-Move clock, $\ece$ widens to $5.20\pp$. Because administrative end dates often lag the actual moment an event's outcome becomes certain, prices observed near the administrative close reflect post-resolution states rather than real-time informational learning.

\subsection{The Reverse Favourite--Longshot Regularity}

Table~\ref{tab:flb} details the reliability profile across the price distribution at $\Th{7d}$. In equal-count weighting, Polymarket exhibits a persistent \emph{reverse favourite--longshot bias}: longshots ($p \in [0.05, 0.10]$) are underpriced by $+3.4\pp$, while extreme favourites ($p \in [0.90, 0.95]$) are overpriced by $-12.3\pp$ ($95\%$ CI: $[-14.6, -10.2]\pp$).

\begin{table}[htbp]
\centering
\small
\caption{Reliability curve points at $\Th{7d}$. Signed gap is realised frequency minus mean price ($\bar{y} - \bar{p}$).}
\label{tab:flb}
\begin{tabular}{l c c c}
\toprule
\textbf{Price Band} & \textbf{Count-Weighted Gap} & \textbf{\SI{95}{\percent} Confidence Interval} & \textbf{Volume-Weighted Gap} \\
\midrule
$[0.05, 0.10]$ & $+3.4\pp$ & $[+2.7, +4.2]\pp$ & $+1.1\pp$ \\
$[0.70, 0.80]$ & $-3.4\pp$ & $[-4.5, -2.3]\pp$ & $+2.8\pp$ \\
$[0.80, 0.90]$ & $-6.6\pp$ & $[-8.4, -5.0]\pp$ & $+9.0\pp$ \\
$[0.90, 0.95]$ & $-12.3\pp$ & $[-14.6, -10.2]\pp$ & $+6.3\pp$ \\
$\ge 0.95$ & $-1.3\pp$ & $[-1.9, -0.7]\pp$ & $+0.2\pp$ \\
\bottomrule
\end{tabular}
\end{table}

\begin{figure}[htbp]
\centering
\includegraphics[width=0.86\textwidth]{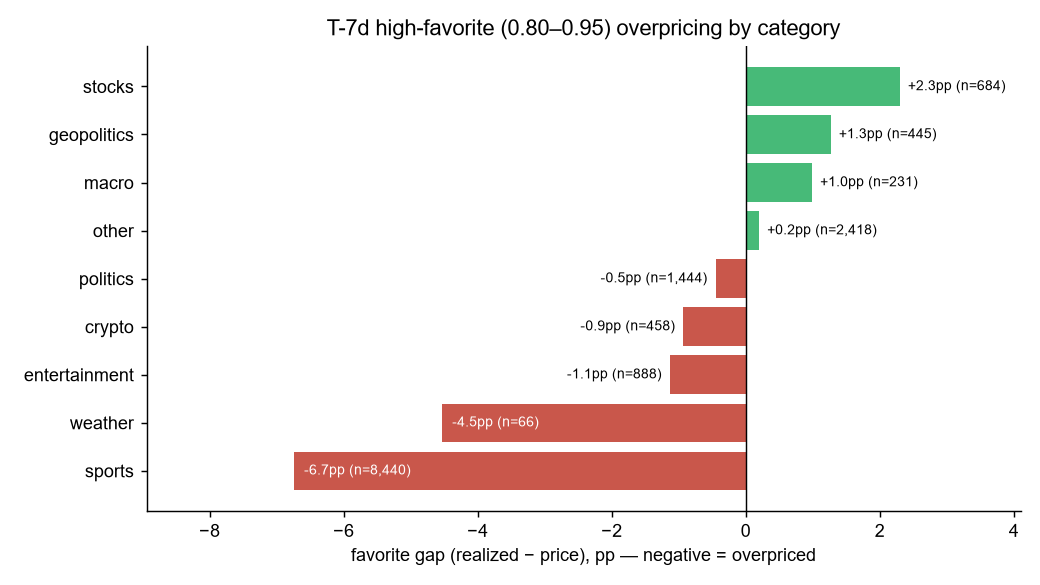}
\caption{Realised frequency minus price for $\Th{7d}$ favourites ($p \in [0.80, 0.95)$) across categories.}
\label{fig:highfav-category}
\end{figure}

Crucially, economic weighting fundamentally alters this conclusion. When weighted by pre-cutoff volume, the gap in the $[0.90, 0.95]$ favourite bucket shifts from $-12.3\pp$ to $+6.3\pp$. As shown in Figure~\ref{fig:highfav-category}, the count-weighted favourite anomaly is heavily driven by sports contracts (gap of $-6.90\pp$), where the median market had accumulated only \$37 of trading volume. Equal weighting confers outsized influence onto thousands of micro-stakes sports markets; in deep, liquid categories (politics, macroeconomics), favourites are well-calibrated.

\subsection{Predictive Efficiency: Machine Learning Holdout Benchmark}

To test predictive efficiency, we train a leakage-safe LightGBM model using only known-at-time price dynamics, trade age, volume, and categorization features on data prior to 1 January 2026, evaluating performance on a temporal holdout of \num{228809} observations in 2026.

\begin{figure}[htbp]
\centering
\includegraphics[width=0.90\textwidth]{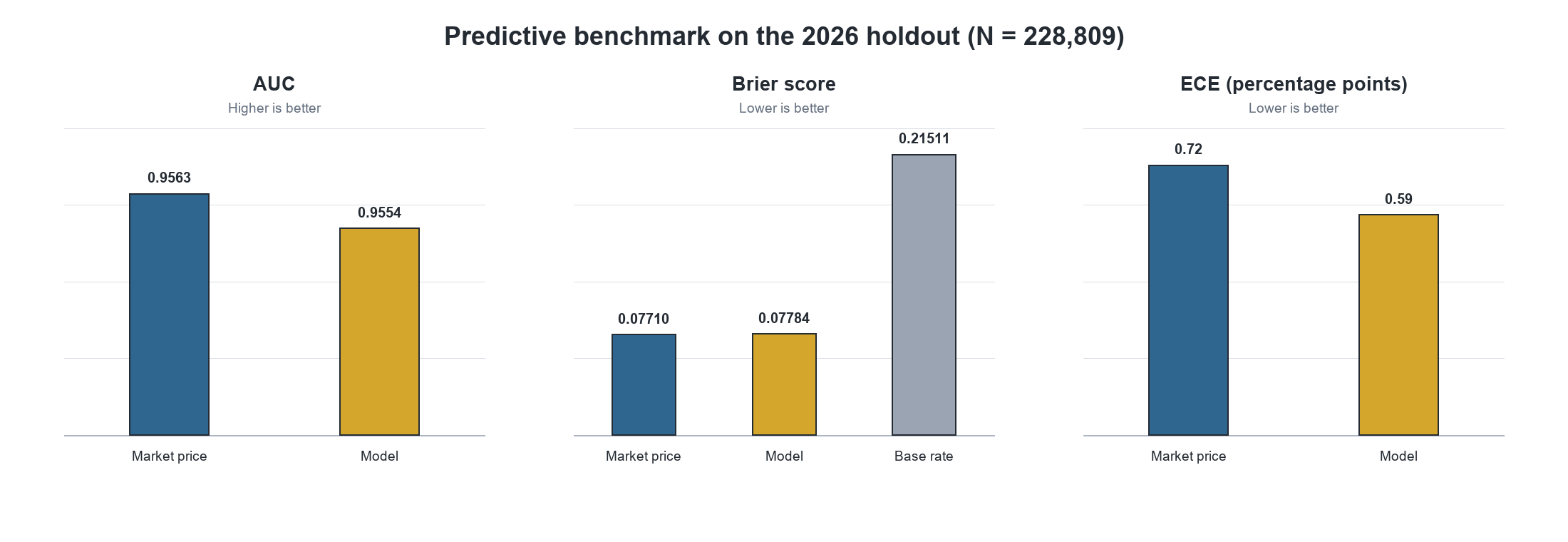}
\caption{Out-of-sample predictive benchmark on \num{228809} temporal holdout observations (2026). The market price outperforms the fitted model on AUC and Brier Score.}
\label{fig:predictive-benchmark}
\end{figure}

As shown in Figure~\ref{fig:predictive-benchmark}, the predictive model achieves an out-of-sample AUC of \num{0.9554} and a Brier Score of \num{0.07784}, compared to an AUC of \num{0.9563} and Brier Score of \num{0.07710} for the contemporaneous market price itself. Although the model achieves a marginally lower scalar $\ece$ ($0.59\pp$ vs.\ $0.72\pp$), it fails to generate incremental discriminative power over the raw price.

\subsection{Execution Efficiency: Taker Attrition and Maker Capacity}

Finally, we subject candidate trading strategies to execution tests using historical Level-2/Level-3 order books. Strategy proxies that exploit the count-weighted reverse favourite--longshot bias appear highly lucrative under equal-stake assumptions ($+25.0\%$ return on fade-favourite and $+20.6\%$ on back-longshot in 2025--2026). However, weighting positions by pre-entry liquidity causes returns to collapse to $-50.7\%$ and $-25.5\%$, respectively.

\begin{table}[htbp]
\centering
\small
\caption{Holdout performance of order-book strategy families after a \SI{2}{\percent} fee and half-spread cost.}
\label{tab:deepbook}
\begin{tabular}{l l r r}
\toprule
\textbf{Order-Book Depth} & \textbf{Signal Family} & \textbf{Sample ($N$)} & \textbf{Net Holdout Return} \\
\midrule
25-Level Depth & Thin-Book Favourite & 30 & $-50.2\%$ \\
25-Level Depth & Order-Book Imbalance & 209 & $-19.3\%$ \\
25-Level Depth & Wide-Spread Reversal & 146 & $-19.7\%$ \\
\midrule
Full Book & Thin-Book Favourite & 32 & $-53.4\%$ \\
Full Book & Order-Book Imbalance & 203 & $-14.6\%$ \\
Full Book & Wide-Spread Reversal & 140 & $-16.1\%$ \\
\bottomrule
\end{tabular}
\end{table}

Table~\ref{tab:deepbook} reports the out-of-sample performance of microstructure taker signals evaluated on Telonex order books. After deducting Polymarket's \SI{2}{\percent} fee and half-spread crossing costs, every strategy family posts severe double-digit negative returns. The thin-book signal, which yielded $+100\%$ in-sample, suffers a $-53.4\%$ out-of-sample collapse, illustrating severe data overfitting.

\begin{figure}[htbp]
\centering
\includegraphics[width=0.90\textwidth]{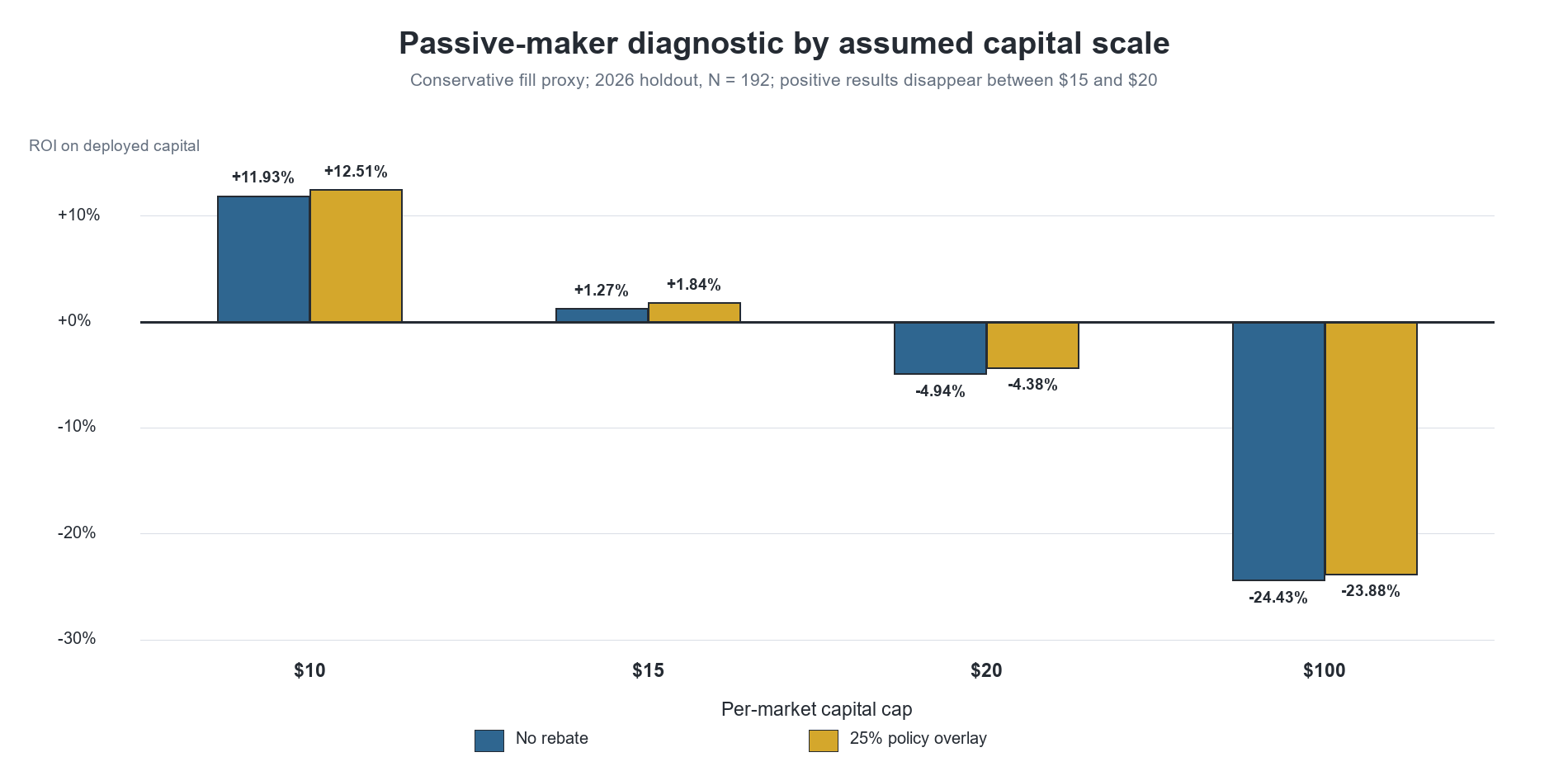}
\caption{Passive market-maker return on deployed capital across capital caps per market under conservative fill assumptions (with and without a \SI{25}{\percent} rebate overlay).}
\label{fig:maker-scalability}
\end{figure}

The only qualified positive result arises in passive market making (Figure~\ref{fig:maker-scalability}). Under an assumed fill model with adverse-selection buffers, a passive liquidity-provision strategy earns $+11.93\%$ net return when capped at \$10 per market and $+1.27\%$ at \$15. However, returns turn negative at \$20 ($-4.94\%$) and plunge to $-24.43\%$ at \$100. Because queue priority, unexecuted cancellations, and adverse selection on toxic fills cannot be fully verified, this micro-capacity edge cannot be interpreted as scalable alpha.

\section{Discussion and Implications}
\label{sec:discussion}

Our results provide empirical support for the Grossman--Stiglitz paradox in modern decentralized markets \citep{grossman1980}: perfect informational efficiency is impossible because market participants require compensation for costly information acquisition. In Polymarket, prices are highly informative and efficient precisely where enough capital is at stake to incentivize market makers and informed traders. Conversely, statistically significant mispricings persist in thinly traded contracts because the costs of trading (wide bid--ask spreads, execution risk, illiquidity, and fees) exceed the expected profit from correcting the price.

Methodologically, our findings underscore three critical guidelines for prediction-market econometrics:
\begin{enumerate}
    \item \textbf{Equal vs.\ Volume Weighting:} Equal-count averages weight the vast long tail of \$10--\$50 contracts equally with multi-million-dollar markets, creating spurious behavioral anomalies that disappear under capital weighting.
    \item \textbf{Measurement Clocks:} Administrative countdowns confound information arrival with contract settlement delays. Future studies must employ event-anchored or information-driven clocks to evaluate price discovery.
    \item \textbf{Execution Validation:} A statistical departure from calibration must never be equated with tradable alpha without verifying order-book depth, fees, and capacity constraints.
\end{enumerate}

\section{Conclusion}
\label{sec:conclusion}

This paper has evaluated the informational and execution efficiency of Polymarket across 766 million trades and nearly half a million resolved markets from 2022 to 2026. Across a three-tier testing framework, we find that Polymarket is highly calibrated and predictive in aggregate, and that external machine-learning models fail to outperform raw market prices. Prominent statistical regularities---including reverse favourite--longshot bias and near-close learning curves---are shown to be artifacts of equal weighting, illiquidity, and administrative timing. When subjected to realistic execution costs and order-book depth constraints, candidate trading strategies fail to generate scalable alpha. We conclude that modern decentralized prediction markets are remarkably efficient aggregation engines where liquidity exists, while apparent inefficiencies represent the unexploitable friction of market thinness.


\end{document}